\documentclass[aps,prl,twocolumn,superscriptaddress,nofootinbib,floatfix]{revtex4-2}

\usepackage{amsmath,amssymb,amsfonts}
\usepackage{bm}

\usepackage[compat=1.1.0]{tikz-feynman}
\usepackage{braket}
\usepackage{float}
\usepackage{booktabs} 
\usepackage{hyperref}
\usepackage[normalem]{ulem}
\hypersetup{pdftitle={},pdfcreator={},linkcolor=[rgb]{0.15,0.35,0.75},colorlinks=true,citecolor=[rgb]{0.675,0,0.2},urlcolor=[rgb]{0.15,0.35,0.65}}

\usepackage{comment}
\usepackage{color} 
\usepackage{graphics}

\newcommand{\as}{\alpha_s}

\newcommand{\sweff}[1]{\sin^2\theta_{\text{eff}}^{#1}}

\newcommand{\G}{\mathcal{G}}

\begin{document}

\tikzset{
photon/.style={decorate, draw=black,
    decoration={coil,aspect=0,segment length=3pt,amplitude=1pt}},    
Zboson/.style={decorate, draw=blue,
    decoration={snake,aspect=0,segment length=3pt,amplitude=1pt}},   
Wboson/.style={decorate, draw=red,
    decoration={snake,aspect=0,segment length=3pt,amplitude=1pt}},   
gluon/.style={decorate, draw=black,
    decoration={coil,aspect=0.5,segment length=3pt,amplitude=1pt}},
fermion/.style={draw=black,
      postaction={decorate},decoration={markings,mark=at position .55
        with {\arrow[draw=black]{>}}}},   
scalar/.style={draw=black,
      postaction={decorate},decoration={}},           
vector/.style={decorate, decoration={snake}, draw} 
}

\title{Higher-Order Corrections to the Quark Effective Weak Mixing Angle}

\author{Tanmoy Pati}
\email{tanmoy.pati@niser.ac.in}
\affiliation{School of Physical Sciences, National Institute of Science Education and Research, 752050 Jatni, India}
\affiliation{Homi Bhabha National Institute, Training School Complex, Anushakti Nagar, Mumbai 400094, India}

\author{Narayan Rana}
\email{narayan.rana@niser.ac.in}
\affiliation{School of Physical Sciences, National Institute of Science Education and Research, 752050 Jatni, India}
\affiliation{Homi Bhabha National Institute, Training School Complex, Anushakti Nagar, Mumbai 400094, India}

\author{Alessandro Vicini}
\email{alessandro.vicini@mi.infn.it}
\affiliation{Dipartimento di Fisica ``Aldo Pontremoli'', University of Milano and INFN, Sezione di Milano,
Milano, I-20133, Italy}

\date{\today}

\begin{abstract}
We investigate the impact of pure quantum chromodynamics (QCD) and mixed QCD-electroweak (EW) vertex corrections to the quark effective weak mixing angle, up to third order. While non-singlet QCD corrections cancel in the ratio of the vector and axial-vector form factors for massless external quarks, singlet contributions do not cancel. In particular, the large mass splitting in the third quark generation induces sizable axial singlet contributions to the weak mixing angle, starting at two-loop in QCD. We also compute the previously unavailable top-quark mass-dependent photonic axial singlet contribution at three loops. We find that the two-loop pure-QCD corrections are large and shift the bottom quark effective weak mixing angle by $\mathcal{O}(10^{-3})$, whereas the three-loop pure-QCD and mixed QCD-EW corrections are important for precision studies at future colliders. Our results constitute an important contribution for a statistically significant comparison between the theoretical prediction and the experimental determination of the quark effective weak mixing angle at the $\mathcal{O}(10^{-4})$ level.
\end{abstract}

\maketitle

\section{Introduction}
Precision measurements of the effective weak mixing angle, $\sweff{f}$, defined at the $Z$ resonance provide one of the most stringent tests of the Standard Model (SM), with indirect sensitivity to physics beyond the SM. The leptonic effective weak mixing angle, $\sweff{\ell}$, has been determined with an uncertainty of $1.6\times 10^{-4}$ from the combined LEP and SLD asymmetry measurements~\cite{ALEPH:2005ab} and is also probed through neutral-current Drell-Yan measurements at the LHC~\cite{Chiesa:2019nqb}. The quark effective weak mixing angle, $\sweff{q}$, in turn, is extracted from hadronic charge and heavy-flavor forward-backward and left-right asymmetries. The unprecedented statistics anticipated at the Tera-$Z$ stage of the proposed Future Circular Collider (FCC-ee)~\cite{FCC:2018evy} is expected to improve the statistical precision of $Z$-pole asymmetry measurements by more than one order of magnitude, motivating theoretical predictions for $\sweff{q}$ at comparable precision~\cite{FCC:2025lpp}. Meeting this precision goal requires a substantial reduction of the intrinsic theoretical uncertainties associated with missing higher-order radiative corrections. Such corrections impact both the cross sections used to extract $\sweff{q}$ from data and its SM prediction. In this Letter, we focus on the prediction of $\sweff{q}$.

Historically, precision calculations of $\sweff{f}$ have placed considerable emphasis on oblique corrections. The theoretical framework established in the pioneering works of refs.~\cite{Marciano:1980pb,Degrassi:1990tu,Gambino:1993dd,Degrassi:1996ps,Degrassi:2014sxa} was subsequently extended to complete two-loop electroweak (EW) accuracy for leptonic~\cite{Awramik:2004ge,Awramik:2006ar,Awramik:2006uz} and quark~\cite{Awramik:2008gi,Dubovyk:2019szj} effective couplings. These predictions have been supplemented by two-loop ($\mathcal{O}(\alpha_s \alpha)$) oblique~\cite{Djouadi:1987gn,Djouadi:1987di,Kniehl:1989yc,Kniehl:1991gu,Djouadi:1993ss} and vertex~\cite{Fleischer:1992fq,Buchalla:1992zm,Degrassi:1993ij,Chetyrkin:1993jp,Czarnecki:1996ei,Harlander:1998cmq} corrections,
three-loop ($\mathcal{O}(\alpha_s^2 \alpha)$)~\cite{Chetyrkin:1995js,Faisst:2003px,Pati:2025xht,Pati:2026bmf} oblique corrections,
partial three-loop ($\mathcal{O}(\alpha_s\alpha^2)$)~\cite{Chen:2020xot} corrections,
and by four-loop ($\mathcal{O}(\alpha_s^3 \alpha)$)~\cite{Maier:2026lwp} oblique corrections, where $\alpha_s$ and $\alpha$ denote the strong and electromagnetic coupling constants, respectively.
The impact of non-oblique QCD and mixed QCD-EW corrections to the $Zq\bar{q}$ vertex on the prediction of $\sweff{q}$ deserves a dedicated analysis that accounts for all available higher-order contributions.

QCD corrections to the $Zq\bar{q}$ vertex can be classified into non-singlet and singlet contributions, depending on whether the $Z$ boson couples to the external quark line or to a closed quark loop. For massless external quarks, the appropriately renormalized non-singlet QCD corrections to the vector and axial-vector form factors are identical and hence cancel in their ratio. At two-loop QCD, the singlet contributions arise only in the axial-vector form factor and cancel upon summing over a mass-degenerate quark weak-isospin doublet. Although this cancellation holds for the first two generations in the massless approximation, it is spoiled by the large mass splitting between the top and bottom quarks. Consequently, a finite pure-QCD contribution to $\sweff{q}$ arises already at $\mathcal{O}(\as^2)$, and must be accounted for in precision predictions. 

In this Letter, we systematically investigate higher-order vertex corrections to $\sweff{q}$ for up- and down-type massless quarks, including the subset of bottom-quark contributions that do not involve charged-current corrections. We first evaluate the $\mathcal{O}(\as^2)$ pure-QCD correction. We then evaluate the three-loop pure-QCD ($\mathcal{O}(\as^3)$) and mixed QCD-EW ($\mathcal{O}(\alpha_s^2\alpha)$) vertex corrections, retaining the dominant heavy-top effects. We also compute the previously unavailable top-mass-dependent axial singlet contribution at $\mathcal{O}(\alpha_s^2\alpha)$ involving a virtual photon. We show that these contributions induce significant shifts of the predictions. Hence these results provide an important step toward theoretical predictions for the quark effective weak mixing angles at the precision required by FCC-ee.

\section{Theoretical framework  }
The tree-level vertex describing the coupling of a $Z$ boson to a fermion $f$ is given by
\begin{equation}
 \Gamma^\mu_{Z f\bar{f}} = i  \frac{g}{c_w} \gamma^\mu \left( g_v^f - g_a^f \gamma_5 \right) \delta_{ij},
 \label{eq:vertex}
\end{equation}
where $g$ is the $\mathrm{SU}(2)_L$ gauge coupling, related to the electric charge by $e = g s_w$, and $c_w$ ($s_w$) denotes the cosine (sine) of the weak mixing angle. The color factor $\delta_{ij}$ applies to quarks. The tree-level vector and axial-vector couplings are defined as
\begin{equation}
  g_v^f = \frac{T_3^f}{2} - e_f s_w^2 \,, \qquad g_a^f = \frac{T_3^f}{2} \,,
\end{equation}
where $e_f$ is the electric charge of the fermion in units of $e$ and $T_3^f$ is the third component of its weak isospin. In the on-shell mass convention, $s_w^2=1-m_W^2/m_Z^2$, where $m_Z$ and $m_W$ are the on-shell masses of the $Z$ and $W$ bosons, respectively.

To define the effective weak mixing angle, 
we express the vector and axial-vector components of the renormalized effective $Zf\bar{f}$ vertex in terms of the form factors $\G_v^f$ and $\G_a^f$,
\begin{equation}
 \Gamma^\mu_{Z f\bar{f}} = i \frac{g}{c_w} \gamma^\mu
 \left( \G_v^f - \G_a^f \gamma_5 \right) \delta_{ij}.
 \label{eq:effVertex}
\end{equation}
We have restricted ourselves to the relevant Dirac structures in the massless external fermion limit. The form factors reduce to $g_v^f$ and $g_a^f$ at tree level. Any common multiplicative normalization of the two form factors cancels in their ratio. For a fermion, 
$\sweff{f}$ is defined as
\begin{equation}
 \sweff{f} \equiv \frac{T_3^f}{2e_f}
 \left(1- \operatorname{Re} \left\{ \frac{\G_v^f(m_Z^2)}{\G_a^f(m_Z^2)} \right\} \right).
 \label{eq:sweff}
\end{equation}
Here, the real part is taken after forming the ratio of the generally complex form factors.

The shift in the weak mixing angle, $\delta_s^f=\sweff{f}-s_w^2$, can be obtained by evaluating the $Z f\bar{f}$ form factors order by order in perturbation theory. In our decomposition, the radiative corrections are organized into three classes: genuine vertex corrections, oblique corrections, and, beyond one loop, factorized products of lower-order vertex and oblique corrections.
Focusing on $\sweff{q}$, we expand the form factors in $a_s=\alpha_s/(4\pi)$ and $a_e=\alpha/(4\pi)$ as
\begin{align}
\G_v^q &= g_v^q \{ 1 
 + a_s F^v_{10}
 + a_s^2 F^v_{20}
 + a_s^3 F^v_{30} \}
\nonumber\\& \quad 
 + a_e (F^v_{01}+K_{01})
 + a_s a_e (F^v_{11}+F^v_{10}K_{01}+K_{11})
\nonumber\\& \quad
 + a_s^2 a_e (F^v_{21}+F^v_{20}K_{01}
 + F^v_{10}K_{11}+K_{21}) 
 + \cdots 
\nonumber\\
\G_a^q &= g_a^q \{ 1 
 + a_s F^a_{10}
 + a_s^2 F^a_{20}
 + a_s^3 F^a_{30} \}
\nonumber\\& \quad
 + a_e F^a_{01}
 + a_s a_e F^a_{11}
 + a_s^2 a_e F^a_{21}
 + \cdots 
\label{eq:ffexp} 
\end{align}
Here, $F^{v,a}_{ij}$ denote the coefficients of the genuine vertex corrections of $\mathcal{O}(\alpha_s^i\alpha^j)$, with the flavor dependence left implicit. In the normalization of eq.~\eqref{eq:ffexp}, the pure-QCD coefficients are normalized to the corresponding tree-level couplings, whereas the EW and mixed QCD-EW coefficients enter additively. The oblique contributions to the vector form factor are parametrized by
$K_{ij}=-e_q s_w^2\Delta\kappa_{ij}$,
where $\Delta\kappa_{ij}$ denotes the coefficient of $a_s^i a_e^j$ in the oblique part.
Oblique corrections constitute a major contribution to $\delta_s^q$. In the absence of an EW loop, there are no pure-QCD oblique contributions, i.e., $K_{i0}=0$. When separating the shift into vertex and oblique contributions, we assign the purely oblique terms to the latter and include any surviving vertex-oblique products in the former.

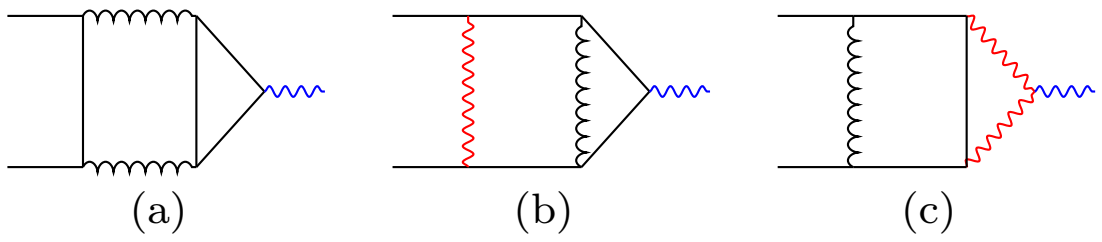
\begin{figure}[h]
\centering
\begin{tikzpicture}[scale=0.5]
 \draw[scalar]  (-4,1) -- (-3.0,1);
 \draw[gluon]  (-3.0,1) -- (-1.5,1);
 \draw[scalar]  (-1.5,1) -- (-0.6,0);
 \draw[scalar]  (-4,-1) -- (-3.0,-1);
 \draw[gluon]  (-3.0,-1) -- (-1.5,-1);
 \draw[scalar]  (-1.5,-1) -- (-0.6,0);
 \draw[Zboson] (-0.6,0) -- (0.2,0);
 \draw[scalar]  (-1.5,-1) -- (-1.5,1); 
 \draw[scalar]  (-3.0,-1) -- (-3.0,1); 
 \node at (-2,-1.6) {\footnotesize (a)};
\end{tikzpicture}
~~
\begin{tikzpicture}[scale=0.5]
 \draw[scalar]  (-4,1) -- (-3.0,1);
 \draw[scalar]  (-3.0,1) -- (-1.5,1);
 \draw[scalar]  (-1.5,1) -- (-0.6,0);
 \draw[scalar]  (-4,-1) -- (-3.0,-1);
 \draw[scalar]  (-3.0,-1) -- (-1.5,-1);
 \draw[scalar]  (-1.5,-1) -- (-0.6,0);
 \draw[Zboson] (-0.6,0) -- (0.2,0); 
 \draw[gluon]  (-1.5,-1) -- (-1.5,1); 
 \draw[Wboson]  (-3.0,-1) -- (-3.0,1); 
 \node at (-2,-1.6) {\footnotesize (b)};
\end{tikzpicture}
~~
\begin{tikzpicture}[scale=0.5]
 \draw[scalar]  (-4,1) -- (-3.0,1);
 \draw[scalar]  (-3.0,1) -- (-1.5,1);
 \draw[Wboson]  (-1.5,1) -- (-0.6,0);
 \draw[scalar]  (-4,-1) -- (-3.0,-1);
 \draw[scalar]  (-3.0,-1) -- (-1.5,-1);
 \draw[Wboson]  (-1.5,-1) -- (-0.6,0);
 \draw[Zboson] (-0.6,0) -- (0.2,0); 
 \draw[scalar]  (-1.5,-1) -- (-1.5,1); 
 \draw[gluon]  (-3.0,-1) -- (-3.0,1); 
 \node at (-2,-1.6) {\footnotesize (c)};
\end{tikzpicture}
\caption{Representative two-loop topologies contributing to the $Zq\bar{q}$ vertex: (a) pure-QCD axial singlet and (b,c) mixed QCD-EW non-singlet diagrams.}
\label{fig:feyndia2L}
\end{figure}

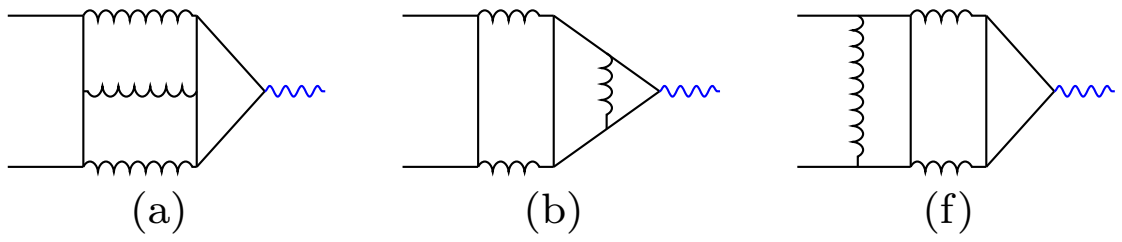
\begin{figure}[h]
\centering
\begin{tikzpicture}[scale=0.5]
 \draw[scalar]  (-4,1) -- (-3,1);
 \draw[gluon]  (-3,1) -- (-1.5,1);
 \draw[scalar]  (-1.5,1) -- (-0.6,0);
 \draw[scalar]  (-4,-1) -- (-3,-1);
 \draw[gluon]  (-3,-1) -- (-1.5,-1);
 \draw[scalar]  (-1.5,-1) -- (-0.6,0);
 \draw[Zboson] (-0.6,0) -- (0.2,0); 
 \draw[gluon]  (-1.5,0) -- (-3,0);
 \draw[scalar]  (-1.5,-1) -- (-1.5,1); 
 \draw[scalar]  (-3,-1) -- (-3,1); 
 \node at (0.35,0) {$~$};
 \node at (-2,-1.6) {\footnotesize (a)};
\end{tikzpicture}
\hspace{0.05cm}
\begin{tikzpicture}[scale=0.5]
 \draw[scalar]  (-4,1) -- (-3,1);
 \draw[gluon]  (-3,1) -- (-2,1);
 \draw[scalar]  (-2,1) -- (-0.6,0);
 \draw[scalar]  (-4,-1) -- (-3,-1);
 \draw[gluon]  (-3,-1) -- (-2,-1);
 \draw[scalar]  (-2,-1) -- (-0.6,0);
 \draw[Zboson] (-0.6,0) -- (0.2,0); 
 \draw[gluon]  (-1.3,0.5) -- (-1.3,-0.5);
 \draw[scalar]  (-2,-1) -- (-2,1); 
 \draw[scalar]  (-3,-1) -- (-3,1); 
 \node at (0.35,0) {$~$};
 \node at (-2,-1.6) {\footnotesize (b)};
\end{tikzpicture}
\hspace{0.05cm}
\begin{tikzpicture}[scale=0.5]
 \draw[scalar]  (-4,1) -- (-2.5,1);
 \draw[gluon]  (-2.5,1) -- (-1.5,1);
 \draw[scalar]  (-1.5,1) -- (-0.6,0);
 \draw[scalar]  (-4,-1) -- (-2.5,-1);
 \draw[gluon]  (-2.5,-1) -- (-1.5,-1);
 \draw[scalar]  (-1.5,-1) -- (-0.6,0);
 \draw[Zboson] (-0.6,0) -- (0.2,0); 
 \draw[gluon]  (-3.2,1) -- (-3.2,-1);
 \draw[scalar]  (-1.5,-1) -- (-1.5,1); 
 \draw[scalar]  (-2.5,-1) -- (-2.5,1); 
 \node at (-2,-1.6) {\footnotesize (f)};
\end{tikzpicture}
\caption{Representative three-loop pure-QCD singlet topologies contributing to the $Zq\bar{q}$ vertex.}
\label{fig:feyndia3L}
\end{figure}

At $\mathcal{O}(\alpha_s)$, $F^a_{10}=F^v_{10}$, so the one-loop QCD corrections cancel in the form-factor ratio and do not contribute to $\delta_s^q$. Starting at two-loop, however, the singlet contributions break the equality between $F^v_{i0}$ and $F^a_{i0}$ ($i \geq 2$). At $\mathcal{O}(\alpha_s^2)$, the axial-vector form factor receives an additional contribution from anomalous triangle diagrams (Fig.~\ref{fig:feyndia2L}(a)), denoted by $F^{a,\mathrm{s}}_{20}$, which has no vector counterpart. As discussed above, the cancellation of these contributions within a mass-degenerate weak-isospin doublet is spoiled by the top-bottom mass splitting, leading to a non-vanishing correction to $\delta_s^q$. 
At three loops, in addition to the axial singlet contributions, the vector form factor receives its first singlet contribution, $F^{v,\mathrm{box}}_{30}$, from diagrams (Fig.~\ref{fig:feyndia3L}(a)) in which the $Z$ boson couples to a closed quark loop connected to the external quark line by three gluons. We refer to these contributions as vector singlet (box-type) contributions.

At $\mathcal{O}(\alpha)$, the EW vertex corrections $F^v_{01}$ and $F^a_{01}$ are not proportional to their respective tree-level couplings with a common proportionality factor, and therefore contribute to $\delta_s^q$. At $\mathcal{O}(\alpha_s\alpha)$, singlet topologies of the type contributing to the two-loop pure-QCD axial-vector form factor are absent, whereas both genuine vertex corrections and factorized contributions, such as $F^v_{10} K_{01}$, enter the form factors. Similarly, at $\mathcal{O}(\alpha_s^2\alpha)$, in addition to genuine non-singlet vertex corrections, the axial singlet and vector singlet contributions, denoted by $F^{a,\mathrm{s}}_{21}$ and $F^{v,\mathrm{box}}_{21}$, respectively, also contribute.

Although ultraviolet (UV) renormalization renders the form factors UV finite, they still contain infrared (IR) singularities associated with massless gauge-boson exchange. These singularities factorize~\cite{Catani:1998bh,Sterman:2002qn,Moch:2005tm,Ravindran:2005vv,Ravindran:2006cg,Becher:2009cu,Gardi:2009qi} into a universal multiplicative operator $Z_{\mathrm{IR}}$, common to the vector and axial-vector form factors for a given external quark flavor. Defining the finite form factors as
\begin{equation}
 \mathcal{H}_{v,a}^q (q^2) =
 \lim_{\epsilon \to 0} \left[ Z_{\mathrm{IR}}^{-1} \G_{v,a}^q (q^2,\epsilon) \right],
 \label{eq:finiteFF}
\end{equation}
we can equivalently express eq.~\eqref{eq:sweff} as
\begin{equation}
 \sweff{q}=\frac{T_3^q}{2e_q}
 \left(1 - \operatorname{Re} \left\{
 \frac{\mathcal{H}_v^q (m_Z^2)}{\mathcal{H}_a^q (m_Z^2)} \right\} \right).
 \label{eq:sweffFinite}
\end{equation}
The common IR-subtraction factor in the ratio makes it possible to extract $\sweff{q}$ directly from the UV-finite form factors. The ratio is consistently expanded to the desired order in $a_s$ and $a_e$ before taking its real part.

The $Z q\bar q$ form factors also enter the factorizable part of resonant fermion-pair production. 
Recent two-loop results include virtual photonic and fermionic EW corrections to Drell-Yan production~\cite{Armadillo:2025mfx,Armadillo:2026wdb}
and $e^+ e^- \to f\bar{f}$~\cite{Freitas:2025vax}, as well as non-factorizable soft-photon corrections in the pole approximation~\cite{Ahmadova:2026ggg}.

\section{Technical details}
Several of the perturbative ingredients required for the evaluation of $\G_v^q$ and $\G_a^q$ are already available in the literature. The one-loop EW form factors were computed in earlier studies \cite{Marciano:1980pb}, and the corresponding corrections to $\delta_s^q$ were investigated also in ref.~\cite{Baur:2001ze}. The two-loop axial singlet form factors with a massive internal quark loop~\cite{Dicus:1985wx,Kniehl:1989qu,Gonsalves:1991qn,Chetyrkin:1993yp,Rijken:1995gi,Bernreuther:2005rw}, as well as the mixed QCD-EW form factors of $\mathcal{O}(\alpha_s\alpha)$, are also known \cite{Bonciani:2019nuy,Bonciani:2020tvf,Bonciani:2021iis,Bonciani:2021zzf}.

At $\mathcal{O}(\alpha_s^3)$, the genuine three-loop vertex contributions relevant to $\delta_s^q$ arise from the vector singlet ($F^{v,\mathrm{box}}_{30}$) and axial singlet ($F^{a,\mathrm{s}}_{30}$) form factors, together with products of lower-order corrections generated by the perturbative expansion of their ratio. Although both singlet contributions originate from diagrams containing a closed quark loop, their flavor structures differ. The vector singlet contributions do not cancel within a mass-degenerate quark doublet, so all quark flavors contribute to the internal loop. In contrast, the axial singlet contributions from the first two generations cancel within a mass-degenerate quark doublet, leaving only the top-bottom doublet. An important distinction is that the top-loop contribution to the vector singlet form factor is power suppressed~\cite{Appelquist:1974tg,Duhr:2021vwj} in the large-$m_t$ limit, whereas its axial singlet contribution exhibits non-decoupling effects~\cite{Kniehl:1989qu,Larin:1994va,Chen:2021rft}, which gives rise to sizable corrections to $\delta_s^q$. We therefore neglect the top-loop contribution to the vector singlet form factor while retaining the full top-mass dependence of the axial singlet contribution. The corresponding pure-QCD axial singlet form factors have been computed in ref.~\cite{Chen:2021rft}.

At $\mathcal{O}(\alpha_s^2\alpha)$, the massless-internal-quark results and the associated master integrals (MIs) are available for several classes of diagrams~\cite{AH:2019pyp,Pati:2025xht,Pati:2026upt}. According to the presence of the virtual EW gauge boson, we decompose the mixed form factors as
\begin{equation}
 F_{21}^{r}=F_{21,\gamma}^{r}+F_{21,Z}^{r}+F_{21,W}^{r},
 \qquad r=v,a,
 \label{eq:ewDecomp}
\end{equation}
where $\gamma$, $Z$, and $W$ denote the photonic and massive weak-boson contributions, respectively. Motivated by the numerical hierarchy of these contributions, discussed in the next section, we retain the top-quark mass dependence in the photonic axial singlet contribution, while neglecting internal-quark mass effects in the massive weak-boson contributions.

The top-mass-dependent axial singlet contribution to $F^a_{21,\gamma}$ is, to the best of our knowledge, not available in the literature. Although the corresponding three-loop pure-QCD axial singlet form factors with a massive internal quark have been computed, the mixed QCD-QED result cannot be obtained from the QCD form factor by a straightforward Abelianization~\cite{AH:2019pyp,Pati:2026upt}. The required MIs belong to integral families encountered in the pure-QCD calculation. However, their explicit expressions are not readily available. We therefore evaluate them independently.

We generate the Feynman diagrams using \texttt{QGRAF}~\cite{Nogueira:1991ex} and perform the Lorentz and Dirac algebra using in-house \texttt{FORM}~\cite{Ruijl:2017dtg} routines. The resulting scalar integrals are reduced to a basis of 161 MIs by integration-by-parts identities~\cite{Tkachov:1981wb,Chetyrkin:1981qh,Laporta:2001dd} using \texttt{Kira 3}~\cite{Lange:2025fba}. We determine the analytic boundary conditions in the large-top-mass limit, $q^2/m_t^2\to 0$, using the method of asymptotic expansion~\cite{Smirnov:2023bxf,Liu:2022chg}, which reduces the boundary integrals to bubble integrals. The MIs are then evaluated as analytic series expansions about $q^2/m_t^2=0$. The radius of convergence of these expansions covers the physical point $q^2=m_Z^2$. Retaining 30 terms in the series, we find agreement to 45 digits with independent numerical evaluations performed using \texttt{AMFlow}~\cite{Liu:2022chg}.

\section{Results}
We now present the numerical impact of the pure-QCD and mixed QCD-EW vertex corrections on $\sweff{q}$ in $G_\mu$-scheme, 
where the EW input parameters are the Fermi constant $G_\mu, m_Z$ and $m_W$. 
For our numerical evaluation, we use the following input parameters:
$m_Z$ = 91.153 GeV,
$m_W$ = 80.358 GeV,
$m_t$ = 172.5 GeV,
the Higgs boson mass $m_H$ = 125.2 GeV,
$G_\mu=1.166 378 \times10^{-5}$ GeV$^{-2}$,
and $\alpha_s (m_t)=0.1070$.
The renormalization scale is fixed to $\mu_R=m_t$ throughout.

To illustrate the relative importance of the various radiative corrections, we present the vertex and oblique contributions to $\delta_s^q$ separately. Following the perturbative expansion in eq.~\eqref{eq:ffexp}, we write
\begin{equation}
 \delta_s^q=\sum_{m,n}
 a_s^m a_e^n\left[
 \delta_{s,\text{vertex}}^{q,(m,n)}+
 \delta_{s,\text{oblique}}^{(m,n)}\right],
 \label{eq:deltaExpansion}
\end{equation}
where the coefficients are obtained by consistently expanding the ratio of the vector and axial-vector form factors. Here, we associate the purely oblique contribution with $\delta_{s,\text{oblique}}^{(m,n)}$ and include any surviving products of vertex and oblique corrections in the vertex coefficient $\delta_{s,\text{vertex}}^{q,(m,n)}$. The latter thus contains the flavor-dependent contributions to $\delta_s^q$.

The numerical results for massless external up- and down-type quarks are presented in Tables~\ref{tab:resup} and~\ref{tab:resdown}, respectively. The second and third columns contain the perturbative coefficients of the oblique and vertex contributions, whereas the last column gives the corresponding shift in $\sweff{q}$ at each perturbative order, including the appropriate powers of the couplings. 
For external bottom quarks, the results in Table~\ref{tab:resdown} apply in the massless-bottom approximation to the subset of contributions without internal flavor-changing charged-current interactions. Contributions involving a massive internal top quark through a charged-current interaction require additional treatment.
\begin{table}[h]
\centering
\renewcommand{\arraystretch}{1.4} 
\setlength{\tabcolsep}{8pt} 
\begin{tabular}{|c|c|c|c|}
\hline 
$(m,n)$ & ${\delta_{s,\text{oblique}}^{(m,n)}}$ & ${\delta_{s,\text{vertex}}^{u,(m,n)}}$   & $10^6 \times \delta_s^u$ \\ 
\hline\hline 
${(0,1)}$ & $13.9828$ & $1.4582$ & $+9283.28$ \\
\hline
${(2,0)}$ & $-$ & $4.4358$ & $+321.61$ \\
\hline
${(1,1)}$ & $-159.4247$ & $6.1431$ & $-784.68$ \\
\hline
${(3,0)}$ & $-$ & $-29.5919$ & $-18.27$ \\
\hline
${(2,1)}$ & $-3784.4653$ & $-316.7421$ & $-178.77$ \\
\hline
\end{tabular}
\caption{Corrections to $\sweff{q}$ induced by the oblique and vertex contributions, as defined in eq.~\ref{eq:deltaExpansion}, for massless external up-type quarks. The last column gives the shift at each perturbative order, multiplied by the corresponding coupling constants.}
\label{tab:resup}
\end{table}
\begin{table}[h]
\centering
\renewcommand{\arraystretch}{1.4} 
\setlength{\tabcolsep}{8pt} 
\begin{tabular}{|c|c|c|c|}
\hline 
$(m,n)$ & ${\delta_{s,\text{oblique}}^{(m,n)}}$ & ${\delta_{s,\text{vertex}}^{d,(m,n)}}$   & $10^6 \times \delta_s^d$ \\ 
\hline\hline 
${(0,1)}$ & $13.9828$ & $1.2618$ & $+9165.16$ \\
\hline
${(2,0)}$ & $-$ &  $-15.3672$ & $-1114.15$ \\
\hline
${(1,1)}$ & $-159.4247$ & $6.5606$ & $-782.54$ \\
\hline
${(3,0)}$ & $-$ & $98.2827$ & $+60.67$ \\
\hline
${(2,1)}$ & $-3784.4653$ & $571.0587$ & $-140.07$ \\
\hline
\end{tabular}
\caption{Same as Table~\ref{tab:resup}, but for massless external down-type quarks.}
\label{tab:resdown}
\end{table}

We first observe that the pure-QCD corrections, particularly those of $\mathcal{O}(\alpha_s^2)$, are sizeable, 
and, to the best of our knowledge, have never been discussed before. The three-loop corrections of $\mathcal{O}(\alpha_s^3)$ are also important in view of the precision anticipated at FCC-ee, 
and are essential to fully exploit its statistical sensitivity in global EW fits~\cite{deBlas:2021wap}. 
As discussed in the previous sections, two classes of genuine three-loop pure-QCD vertex corrections contribute to $\delta_s^q$: the axial singlet and vector singlet (box-type) contributions. The dominant correction originates from the axial singlet form factor $F^{a,\mathrm{s}}_{30}$, for which the top-quark mass dependence is retained. This axial singlet contribution amounts to $-16.48 \times 10^{-6}$ for up-type quarks and $57.10 \times 10^{-6}$ for down-type quarks. In comparison, the vector singlet contribution $F^{v,\mathrm{box}}_{30}$, evaluated with massless internal quarks, induces a shift in $\sweff{q}$ of $-1.78\times 10^{-6}$ and $3.57\times 10^{-6}$ for up- and down-type quarks, respectively. Since the corresponding top-loop contribution is power suppressed in the large-$m_t$ limit, we neglect it for the vector singlet contribution.

The mixed QCD-EW corrections of $\mathcal{O}(\alpha_s^2\alpha)$ are likewise relevant at the precision targeted by FCC-ee. While the oblique part at this order has been known for three decades, the vertex correction is new and induces an additional shift in $\sweff{q}$ of approximately $-13.81 \times 10^{-6}$ for up-type quarks and $24.89 \times 10^{-6}$ for down-type quarks. These shifts are significant in view of the anticipated statistical sensitivity at the FCC-ee. The non-singlet corrections of the photonic contribution for massless external quarks cancel in the form-factor ratio, leaving only singlet contributions of the axial and box types in the genuine photonic vertex correction. In contrast, for the massive weak-boson contributions, $F^r_{21,Z}$ and $F^r_{21,W}$ ($r=v,a$), this cancellation does not hold in general, and non-singlet, axial singlet, and box-type contributions can all enter~\cite{Pati:2025ivg,Pati:2025xht,Pati:2026fjj}. Within this classification, axial singlet sector demands particular attention because heavy-quark mass effects are not power suppressed. Considering massless internal quarks, the axial singlet contributions from $F^a_{21,\gamma}$ induces shift in $\sweff{q}$ of $\mathcal{O}(10^{-7})$, whereas the corresponding contributions from $F^a_{21,Z}$ and $F^a_{21,W}$ are of $\mathcal{O}(10^{-8})$. Motivated by this numerical hierarchy and the potential importance of heavy-top effects in the axial singlet sector, we retain the top-quark mass dependence in $F^a_{21,\gamma}$
while evaluating the massive weak-boson contributions with massless internal quarks, where neglected heavy-top effects are expected to be small. We also omit power-suppressed top-loop terms in the box-type diagrams.

The inclusion of QCD and mixed QCD-EW vertex corrections in the precision prediction of $\sweff{q}$ is essential to reduce theoretical uncertainties below the level $\mathcal{O}(10^{-6})$. In pure QCD, non-vanishing axial-singlet terms, arising from the large mass splitting in the third generation, shift the prediction, in contrast to the non-singlet contributions, which affect the vector and axial-vector form factors equally and cancel in their ratio. Notably, the second-order pure-QCD corrections alone shift $\sweff{b}$ by $-11 \times 10^{-4}$, exceeding the final statistical sensitivity of $\mathcal{O}(10^{-4})$ anticipated at the future lepton colliders~\cite{FCC:2018byv,CEPCStudyGroup:2018ghi} and therefore cannot be neglected.

\section{Conclusions}
In this Letter, we have investigated the impact of higher-order pure-QCD and mixed QCD-EW vertex corrections on the prediction of the quark effective weak mixing angle, $\sweff{q}$, motivated by the unprecedented precision anticipated at FCC-ee.
Although the non-singlet QCD corrections to the vector and axial-vector form factors cancel in their ratio for the massless external quark, this cancellation does not extend to the singlet sector. Starting at $\mathcal{O}(\as^2)$, the large mass splitting between the top and bottom quarks gives rise to non-vanishing axial singlet contributions. At $\mathcal{O}(\as^3)$, in addition to the axial singlet contributions, vector singlet (box-type) diagrams provide further corrections. Numerically, we find that the two-loop pure-QCD contributions are sizeable in light of 
the precision anticipated at FCC-ee.
The three-loop QCD contributions are relevant to reduce the theoretical uncertainties that affect the global fit of EW observables. 
We have further investigated the mixed QCD-EW vertex corrections at $\mathcal{O}(\as^2\alpha)$, including contributions mediated by photons and massive weak bosons. In particular, we have computed the previously unavailable photonic axial singlet form factor at $\mathcal{O}(\as^2\alpha)$ retaining the top-quark mass dependence. Our study highlights the importance of accounting for heavy-quark mass effects in the axial singlet sector for reliable precision predictions.

Altogether, our results demonstrate that pure-QCD vertex corrections, which have largely been overlooked in available literature, constitute an important ingredient in the theoretical prediction of $\sweff{q}$. The inclusion of these corrections, together with the two- and three-loop mixed QCD-EW contributions, represents a significant step towards matching the theoretical precision with the experimental sensitivity anticipated at FCC-ee.

\section*{Acknowledgments}
AV is supported by the European Research Council (ERC) under grant agreements 101267906 (ERC Advanced Grant Quantum FronTiers).
TP acknowledges support by the INFN - Sezione di Milano, for a visit during the completion of this work.
NR acknowledges the University of Hamburg and the University of Milan for their kind hospitality where part of this work was carried out.

\bibliographystyle{apsrev4-1} 
\bibliography{main}

@article{Baur:2001ze,
    author = "Baur, U. and Brein, O. and Hollik, W. and Schappacher, C. and Wackeroth, D.",
    title = "{Electroweak radiative corrections to neutral current Drell-Yan processes at hadron colliders}",
    eprint = "hep-ph/0108274",
    archivePrefix = "arXiv",
    reportNumber = "KA-TP-26-2001, UB-HET-01-04, UR-1642",
    doi = "10.1103/PhysRevD.65.033007",
    journal = "Phys. Rev. D",
    volume = "65",
    pages = "033007",
    year = "2002"
}

@article{Bonciani:2019nuy,
    author = "Bonciani, Roberto and Buccioni, Federico and Rana, Narayan and Triscari, Ilario and Vicini, Alessandro",
    title = "{NNLO QCD$\times$EW corrections to Z production in the $q\bar{q}$ channel}",
    eprint = "1911.06200",
    archivePrefix = "arXiv",
    primaryClass = "hep-ph",
    reportNumber = "CERN-TH-2019-154, OUTP-19-13P, TIF-UNIMI-2019-17",
    doi = "10.1103/PhysRevD.101.031301",
    journal = "Phys. Rev. D",
    volume = "101",
    number = "3",
    pages = "031301",
    year = "2020"
}

@article{Bonciani:2020tvf,
    author = "Bonciani, Roberto and Buccioni, Federico and Rana, Narayan and Vicini, Alessandro",
    title = "{Next-to-Next-to-Leading Order Mixed QCD-Electroweak Corrections to on-Shell Z Production}",
    eprint = "2007.06518",
    archivePrefix = "arXiv",
    primaryClass = "hep-ph",
    reportNumber = "OUTP-20-07P, TIF-UNIMI-2020-17",
    doi = "10.1103/PhysRevLett.125.232004",
    journal = "Phys. Rev. Lett.",
    volume = "125",
    number = "23",
    pages = "232004",
    year = "2020"
}

@article{Bonciani:2021iis,
    author = "Bonciani, Roberto and Buccioni, Federico and Rana, Narayan and Vicini, Alessandro",
    title = "{On-shell Z boson production at hadron colliders through {\ensuremath{\mathscr{O}}}({\ensuremath{\alpha}}{\ensuremath{\alpha}}$_{s}$)}",
    eprint = "2111.12694",
    archivePrefix = "arXiv",
    primaryClass = "hep-ph",
    doi = "10.1007/JHEP02(2022)095",
    journal = "JHEP",
    volume = "02",
    pages = "095",
    year = "2022"
}

@article{Bonciani:2021zzf,
    author = "Bonciani, Roberto and Buonocore, Luca and Grazzini, Massimiliano and Kallweit, Stefan and Rana, Narayan and Tramontano, Francesco and Vicini, Alessandro",
    title = "{Mixed Strong-Electroweak Corrections to the Drell-Yan Process}",
    eprint = "2106.11953",
    archivePrefix = "arXiv",
    primaryClass = "hep-ph",
    doi = "10.1103/PhysRevLett.128.012002",
    journal = "Phys. Rev. Lett.",
    volume = "128",
    number = "1",
    pages = "012002",
    year = "2022"
}

@article{Pati:2025ivg,
    author = "Pati, Tanmoy and Rana, Narayan",
    title = "{Three loop master integrals for $\mathcal{O}\left(\alpha {\alpha }_{s}^{2}\right)$ corrections to quark form factor}",
    eprint = "2506.15363",
    archivePrefix = "arXiv",
    primaryClass = "hep-ph",
    doi = "10.1007/JHEP10(2025)233",
    journal = "JHEP",
    volume = "10",
    pages = "233",
    year = "2025"
}

@article{Catani:1998bh,
    author = "Catani, Stefano",
    title = "{The Singular behavior of QCD amplitudes at two loop order}",
    eprint = "hep-ph/9802439",
    archivePrefix = "arXiv",
    reportNumber = "CERN-TH-98-42, LPTHE-ORSAY-97-57",
    doi = "10.1016/S0370-2693(98)00332-3",
    journal = "Phys. Lett. B",
    volume = "427",
    pages = "161--171",
    year = "1998"
}

@article{Sterman:2002qn,
    author = "Sterman, George F. and Tejeda-Yeomans, Maria E.",
    title = "{Multiloop amplitudes and resummation}",
    eprint = "hep-ph/0210130",
    archivePrefix = "arXiv",
    reportNumber = "YITP-SB-02-56",
    doi = "10.1016/S0370-2693(02)03100-3",
    journal = "Phys. Lett. B",
    volume = "552",
    pages = "48--56",
    year = "2003"
}

@article{Moch:2005tm,
    author = "Moch, S. and Vermaseren, J. A. M. and Vogt, A.",
    title = "{Three-loop results for quark and gluon form-factors}",
    eprint = "hep-ph/0508055",
    archivePrefix = "arXiv",
    reportNumber = "DESY-05-138, SFT-CPP-05-34, NIKHEF-05-013, DCPT-05-88, IPPP-05-44",
    doi = "10.1016/j.physletb.2005.08.067",
    journal = "Phys. Lett. B",
    volume = "625",
    pages = "245--252",
    year = "2005"
}

@article{Ravindran:2005vv,
    author = "Ravindran, V.",
    title = "{On Sudakov and soft resummations in QCD}",
    eprint = "hep-ph/0512249",
    archivePrefix = "arXiv",
    reportNumber = "HRI-12-2005",
    doi = "10.1016/j.nuclphysb.2006.04.008",
    journal = "Nucl. Phys. B",
    volume = "746",
    pages = "58--76",
    year = "2006"
}

@article{Ravindran:2006cg,
    author = "Ravindran, V.",
    title = "{Higher-order threshold effects to inclusive processes in QCD}",
    eprint = "hep-ph/0603041",
    archivePrefix = "arXiv",
    reportNumber = "HRI-03-2006",
    doi = "10.1016/j.nuclphysb.2006.06.025",
    journal = "Nucl. Phys. B",
    volume = "752",
    pages = "173--196",
    year = "2006"
}

@article{Becher:2009cu,
    author = "Becher, Thomas and Neubert, Matthias",
    title = "{Infrared singularities of scattering amplitudes in perturbative QCD}",
    eprint = "0901.0722",
    archivePrefix = "arXiv",
    primaryClass = "hep-ph",
    reportNumber = "FERMILAB-PUB-09-002-T, MZ-TH-09-01",
    doi = "10.1103/PhysRevLett.102.162001",
    journal = "Phys. Rev. Lett.",
    volume = "102",
    pages = "162001",
    year = "2009",
    note = "[Erratum: Phys.Rev.Lett. 111, 199905 (2013)]"
}

@article{Gardi:2009qi,
    author = "Gardi, Einan and Magnea, Lorenzo",
    title = "{Factorization constraints for soft anomalous dimensions in QCD scattering amplitudes}",
    eprint = "0901.1091",
    archivePrefix = "arXiv",
    primaryClass = "hep-ph",
    reportNumber = "EDINBURGH-2008-35, DFTT-29-2008",
    doi = "10.1088/1126-6708/2009/03/079",
    journal = "JHEP",
    volume = "03",
    pages = "079",
    year = "2009"
}

@article{Nogueira:1991ex,
    author = "Nogueira, Paulo",
    title = "{Automatic Feynman Graph Generation}",
    reportNumber = "IFM-7-91",
    doi = "10.1006/jcph.1993.1074",
    journal = "J. Comput. Phys.",
    volume = "105",
    pages = "279--289",
    year = "1993"
}

@article{Tkachov:1981wb,
    author = "Tkachov, F. V.",
    title = "{A theorem on analytical calculability of 4-loop renormalization group functions}",
    doi = "10.1016/0370-2693(81)90288-4",
    journal = "Phys. Lett. B",
    volume = "100",
    pages = "65--68",
    year = "1981"
}

@article{Chetyrkin:1981qh,
    author = "Chetyrkin, K. G. and Tkachov, F. V.",
    title = "{Integration by parts: The algorithm to calculate $\beta$-functions in 4 loops}",
    doi = "10.1016/0550-3213(81)90199-1",
    journal = "Nucl. Phys. B",
    volume = "192",
    pages = "159--204",
    year = "1981"
}

@article{Laporta:2001dd,
    author = "Laporta, S.",
    title = "{High-precision calculation of multiloop Feynman integrals by difference equations}",
    eprint = "hep-ph/0102033",
    archivePrefix = "arXiv",
    doi = "10.1142/S0217751X00002159",
    journal = "Int. J. Mod. Phys. A",
    volume = "15",
    pages = "5087--5159",
    year = "2000"
}

@article{Lange:2025fba,
    author = "Lange, Fabian and Usovitsch, Johann and Wu, Zihao",
    title = "{Kira 3: integral reduction with efficient seeding and optimized equation selection}",
    eprint = "2505.20197",
    archivePrefix = "arXiv",
    primaryClass = "hep-ph",
    reportNumber = "ZU-TH 39/25, HU-EP-25/17-RTG",
    month = "5",
    year = "2025"
}

@article{Liu:2022chg,
    author = "Liu, Xiao and Ma, Yan-Qing",
    title = "{AMFlow: A Mathematica package for Feynman integrals computation via auxiliary mass flow}",
    eprint = "2201.11669",
    archivePrefix = "arXiv",
    primaryClass = "hep-ph",
    doi = "10.1016/j.cpc.2022.108565",
    journal = "Comput. Phys. Commun.",
    volume = "283",
    pages = "108565",
    year = "2023"
}

@article{Marciano:1980pb,
    author = "Marciano, W. J. and Sirlin, A.",
    title = "{Radiative Corrections to Neutrino Induced Neutral Current Phenomena in the SU(2)-L x U(1) Theory}",
    reportNumber = "COO-2232B-206",
    doi = "10.1103/PhysRevD.22.2695",
    journal = "Phys. Rev. D",
    volume = "22",
    pages = "2695",
    year = "1980",
    note = "[Erratum: Phys.Rev.D 31, 213 (1985)]"
}

@article{Degrassi:1990tu,
    author = "Degrassi, G. and Fanchiotti, S. and Sirlin, A.",
    title = "{Relations Between the On-shell and Ms Frameworks and the M ($W$) - M ($Z$) Interdependence}",
    reportNumber = "Print-90-0343 (NEW YORK)",
    doi = "10.1016/0550-3213(91)90081-8",
    journal = "Nucl. Phys. B",
    volume = "351",
    pages = "49--69",
    year = "1991"
}

@article{Gambino:1993dd,
    author = "Gambino, Paolo and Sirlin, Alberto",
    title = "{Relation between sin**2 Theta-w (m(z)) and sin**2 Theta-effective (leptonic)}",
    eprint = "hep-ph/9309326",
    archivePrefix = "arXiv",
    reportNumber = "NYU-TH-93-09-07",
    doi = "10.1103/PhysRevD.49.R1160",
    journal = "Phys. Rev. D",
    volume = "49",
    pages = "1160--1162",
    year = "1994"
}

@article{Degrassi:2014sxa,
    author = "Degrassi, Giuseppe and Gambino, Paolo and Giardino, Pier Paolo",
    title = "{The $m_{\scriptscriptstyle W}-m_{\scriptscriptstyle Z}$ interdependence in the Standard Model: a new scrutiny}",
    eprint = "1411.7040",
    archivePrefix = "arXiv",
    primaryClass = "hep-ph",
    reportNumber = "RM3-TH-14-19",
    doi = "10.1007/JHEP05(2015)154",
    journal = "JHEP",
    volume = "05",
    pages = "154",
    year = "2015"
}

@article{ALEPH:2005ab,
    author = "Schael, S. and others",
    collaboration = "ALEPH, DELPHI, L3, OPAL, SLD, LEP Electroweak Working Group, SLD Electroweak Group, SLD Heavy Flavour Group",
    title = "{Precision electroweak measurements on the $Z$ resonance}",
    eprint = "hep-ex/0509008",
    archivePrefix = "arXiv",
    reportNumber = "SLAC-R-774",
    doi = "10.1016/j.physrep.2005.12.006",
    journal = "Phys. Rept.",
    volume = "427",
    pages = "257--454",
    year = "2006"
}

@article{Degrassi:1996ps,
    author = "Degrassi, Giuseppe and Gambino, Paolo and Sirlin, Alberto",
    title = "{Precise calculation of M(W), sin**2 theta(W) (M(Z)), and sin**2 theta(eff)(lept)}",
    eprint = "hep-ph/9611363",
    archivePrefix = "arXiv",
    reportNumber = "NYU-TH-96-11-02, MPI-PHT-96-118",
    doi = "10.1016/S0370-2693(96)01677-2",
    journal = "Phys. Lett. B",
    volume = "394",
    pages = "188--194",
    year = "1997"
}

@article{Chetyrkin:1995js,
    author = "Chetyrkin, K. G. and Kuhn, Johann H. and Steinhauser, M.",
    title = "{QCD corrections from top quark to relations between electroweak parameters to order $\alpha_s^2$}",
    eprint = "hep-ph/9504413",
    archivePrefix = "arXiv",
    reportNumber = "SLAC-PUB-6851, SLAC-PUB-95-6851, TTP-95-13",
    doi = "10.1103/PhysRevLett.75.3394",
    journal = "Phys. Rev. Lett.",
    volume = "75",
    pages = "3394--3397",
    year = "1995"
}

@article{Maier:2026lwp,
    author = "Maier, Andreas and Marquard, Peter",
    title = "{Relations between electroweak parameters to order $α_s^3$}",
    eprint = "2610.08282",
    archivePrefix = "arXiv",
    primaryClass = "hep-ph",
    reportNumber = "DESY-26-122",
    month = "10",
    year = "2026"
}

@article{Appelquist:1974tg,
    author = "Appelquist, Thomas and Carazzone, J.",
    title = "{Infrared Singularities and Massive Fields}",
    reportNumber = "Print-74-1486 (HARVARD)",
    doi = "10.1103/PhysRevD.11.2856",
    journal = "Phys. Rev. D",
    volume = "11",
    pages = "2856",
    year = "1975"
}

@article{Chen:2021rft,
    author = "Chen, Long and Czakon, Micha{\l} and Niggetiedt, Marco",
    title = "{The complete singlet contribution to the massless quark form factor at three loops in QCD}",
    eprint = "2109.01917",
    archivePrefix = "arXiv",
    primaryClass = "hep-ph",
    reportNumber = "TTK-21-34, P3H-21-059",
    doi = "10.1007/JHEP12(2021)095",
    journal = "JHEP",
    volume = "12",
    pages = "095",
    year = "2021"
}

@article{Pati:2026bmf,
    author = "Pati, Tanmoy and Rana, Narayan and Vicini, Alessandro",
    title = "{Three loop QCD corrections to electroweak radiative parameters}",
    eprint = "2604.18516",
    archivePrefix = "arXiv",
    primaryClass = "hep-ph",
    doi = "10.1016/j.physletb.2026.140967",
    journal = "Phys. Lett. B",
    volume = "881",
    pages = "140967",
    year = "2026"
}

@article{AH:2019pyp,
    author = "A H, Ajjath and Mukherjee, Pooja and Ravindran, V.",
    title = "{Infrared structure of $SU(N)\times U(1)$ gauge theory to three loops}",
    eprint = "1912.13386",
    archivePrefix = "arXiv",
    primaryClass = "hep-ph",
    doi = "10.1007/JHEP08(2020)156",
    journal = "JHEP",
    volume = "08",
    pages = "156",
    year = "2020"
}

@article{Ruijl:2017dtg,
    author = "Ruijl, Ben and Ueda, Takahiro and Vermaseren, Jos",
    title = "{FORM version 4.2}",
    eprint = "1707.06453",
    archivePrefix = "arXiv",
    primaryClass = "hep-ph",
    month = "7",
    year = "2017"
}

@article{Smirnov:2023bxf,
    author = "Smirnov, V. A.",
    title = "{Simplifying the large-mass expansion of Feynman integrals}",
    eprint = "2307.00387",
    archivePrefix = "arXiv",
    primaryClass = "hep-ph",
    doi = "10.1134/S0040577924060072",
    journal = "Theor. Math. Phys.",
    volume = "219",
    number = "3",
    pages = "986--991",
    year = "2024"
}

@article{Pati:2025xht,
    author = "Pati, Tanmoy and Rana, Narayan and Ravindran, V.",
    title = "{$ \mathcal{O}\left({\alpha}_s^2\alpha \right) $ corrections to quark form factor}",
    eprint = "2512.22992",
    archivePrefix = "arXiv",
    primaryClass = "hep-ph",
    doi = "10.1007/JHEP05(2026)220",
    journal = "JHEP",
    volume = "05",
    pages = "220",
    year = "2026"
}

@article{Pati:2026fjj,
    author = "Pati, Tanmoy and Rana, Narayan and Saha, Avick",
    title = "{${\mathcal{O}}(α_s^2α)$ threshold corrections to inclusive $Z$-boson production}",
    eprint = "2610.31609",
    archivePrefix = "arXiv",
    primaryClass = "hep-ph",
    month = "10",
    year = "2026"
}

@article{Pati:2026upt,
    author = "Pati, Tanmoy and Rana, Narayan",
    title = "{Renormalization of axial anomaly in SU(N)$\times$U(1)}",
    eprint = "2606.20342",
    archivePrefix = "arXiv",
    primaryClass = "hep-ph",
    month = "6",
    year = "2026"
}

@article{Chiesa:2019nqb,
    author = "Chiesa, Mauro and Piccinini, Fulvio and Vicini, Alessandro",
    title = "{Direct determination of $\sin^2 \theta^\ell_{eff}$ at hadron colliders}",
    eprint = "1906.11569",
    archivePrefix = "arXiv",
    primaryClass = "hep-ph",
    reportNumber = "CERN-TH-2019-092",
    doi = "10.1103/PhysRevD.100.071302",
    journal = "Phys. Rev. D",
    volume = "100",
    number = "7",
    pages = "071302",
    year = "2019"
}

@article{FCC:2018evy,
    author = "Abada, A. and others",
    collaboration = "FCC",
    title = "{FCC-ee: The Lepton Collider}: {Future Circular Collider Conceptual Design Report Volume 2}",
    reportNumber = "CERN-ACC-2018-0057",
    doi = "10.1140/epjst/e2019-900045-4",
    journal = "Eur. Phys. J. ST",
    volume = "228",
    number = "2",
    pages = "261--623",
    year = "2019"
}

@article{Dubovyk:2019szj,
    author = "Dubovyk, Ievgen and Freitas, Ayres and Gluza, Janusz and Riemann, Tord and Usovitsch, Johann",
    title = "{Electroweak pseudo-observables and Z-boson form factors at two-loop accuracy}",
    eprint = "1906.08815",
    archivePrefix = "arXiv",
    primaryClass = "hep-ph",
    reportNumber = "DESY-19-103, DESY 19-103, KW 19-005",
    doi = "10.1007/JHEP08(2019)113",
    journal = "JHEP",
    volume = "08",
    pages = "113",
    year = "2019"
}

@article{Awramik:2004ge,
    author = "Awramik, M. and Czakon, M. and Freitas, A. and Weiglein, G.",
    title = "{Complete two-loop electroweak fermionic corrections to $\sin^{2} \theta^{\rm lept}_{\rm eff}$ and indirect determination of the Higgs boson mass}",
    eprint = "hep-ph/0407317",
    archivePrefix = "arXiv",
    reportNumber = "FERMILAB-PUB-04-418-T, DESY-04-173, DCPT-04-88",
    doi = "10.1103/PhysRevLett.93.201805",
    journal = "Phys. Rev. Lett.",
    volume = "93",
    pages = "201805",
    year = "2004"
}

@article{Awramik:2006ar,
    author = "Awramik, M. and Czakon, M. and Freitas, A.",
    title = "{Bosonic corrections to the effective weak mixing angle at O(alpha**2)}",
    eprint = "hep-ph/0605339",
    archivePrefix = "arXiv",
    reportNumber = "DESY-06-057, ZU-TH-11-06",
    doi = "10.1016/j.physletb.2006.07.035",
    journal = "Phys. Lett. B",
    volume = "642",
    pages = "563--566",
    year = "2006"
}

@article{Faisst:2003px,
    author = "Faisst, M. and Kuhn, Johann H. and Seidensticker, T. and Veretin, O.",
    title = "{Three loop top quark contributions to the rho parameter}",
    eprint = "hep-ph/0302275",
    archivePrefix = "arXiv",
    doi = "10.1016/S0550-3213(03)00450-4",
    journal = "Nucl. Phys. B",
    volume = "665",
    pages = "649--662",
    year = "2003"
}

@article{Awramik:2008gi,
    author = "Awramik, M. and Czakon, M. and Freitas, A. and Kniehl, B. A.",
    title = "{Two-loop electroweak fermionic corrections to sin**2 theta**b anti-b(eff)}",
    eprint = "0811.1364",
    archivePrefix = "arXiv",
    primaryClass = "hep-ph",
    reportNumber = "DESY-08-037",
    doi = "10.1016/j.nuclphysb.2008.12.031",
    journal = "Nucl. Phys. B",
    volume = "813",
    pages = "174--187",
    year = "2009"
}

@article{Kniehl:1989qu,
    author = "Kniehl, Bernd A. and Kuhn, Johann H.",
    title = "{QCD Corrections to the Z Decay Rate}",
    reportNumber = "MPI-PAE/PTh-39/89",
    doi = "10.1016/0550-3213(90)90070-T",
    journal = "Nucl. Phys. B",
    volume = "329",
    pages = "547--573",
    year = "1990"
}

@article{Bernreuther:2005rw,
    author = "Bernreuther, W. and Bonciani, R. and Gehrmann, T. and Heinesch, R. and Leineweber, T. and Remiddi, E.",
    title = "{Two-loop QCD corrections to the heavy quark form-factors: Anomaly contributions}",
    eprint = "hep-ph/0504190",
    archivePrefix = "arXiv",
    reportNumber = "PITHA-05-04, FREIBURG-THEP-05-03, ZU-TH-05-05",
    doi = "10.1016/j.nuclphysb.2005.06.025",
    journal = "Nucl. Phys. B",
    volume = "723",
    pages = "91--116",
    year = "2005"
}

@article{FCC:2025lpp,
    author = "Benedikt, M. and others",
    collaboration = "FCC",
    title = "{Future Circular Collider Feasibility Study Report: Volume 1, Physics, Experiments, Detectors}",
    eprint = "2505.00272",
    archivePrefix = "arXiv",
    primaryClass = "hep-ex",
    reportNumber = "CERN-FCC-PHYS-2025-0002",
    doi = "10.1140/epjc/s10052-025-15077-x",
    journal = "Eur. Phys. J. C",
    volume = "85",
    number = "12",
    pages = "1468",
    year = "2025",
    note = "[Erratum: Eur.Phys.J.C 86, 844 (2026)]"
}

@article{Chetyrkin:1993yp,
    author = "Chetyrkin, K. G. and Kwiatkowski, A.",
    title = "{Flavor singlet O (alpha-s**2 m(-)**2 / m(t)*2 corrections to the partial decay rate Gamma (Z ---{\ensuremath{>}} b anti-b)}",
    eprint = "hep-ph/9310229",
    archivePrefix = "arXiv",
    reportNumber = "TTP-93-24, KARLSRUHE-PREPRINT-TTP93--24",
    doi = "10.1016/0370-2693(93)90818-3",
    journal = "Phys. Lett. B",
    volume = "319",
    pages = "307--312",
    year = "1993"
}

@article{Dicus:1985wx,
    author = "Dicus, Duane A. and Willenbrock, Scott S. D.",
    title = "{Radiative Corrections to the Ratio of $Z$ and $W$ Boson Production}",
    reportNumber = "DOE-ER40200-041, UTTG-32-85",
    doi = "10.1103/PhysRevD.34.148",
    journal = "Phys. Rev. D",
    volume = "34",
    pages = "148",
    year = "1986"
}

@article{Gonsalves:1991qn,
    author = "Gonsalves, Richard J. and Hung, Chi-Ming and Pawlowski, Jerzy",
    title = "{Heavy quark triangle diagram contributions to Z boson production in hadron collisions}",
    reportNumber = "UB-HET-92-1",
    doi = "10.1103/PhysRevD.46.4930",
    journal = "Phys. Rev. D",
    volume = "46",
    pages = "4930--4942",
    year = "1992"
}

@article{Czarnecki:1996ei,
    author = "Czarnecki, Andrzej and Kuhn, Johann H.",
    title = "{Nonfactorizable QCD and electroweak corrections to the hadronic Z boson decay rate}",
    eprint = "hep-ph/9608366",
    archivePrefix = "arXiv",
    reportNumber = "TTP-96-28",
    doi = "10.1103/PhysRevLett.77.3955",
    journal = "Phys. Rev. Lett.",
    volume = "77",
    pages = "3955--3958",
    year = "1996"
}

@article{Harlander:1998cmq,
    author = "Harlander, R. and Seidensticker, T. and Steinhauser, M.",
    title = "{Complete corrections of Order alpha alpha-s to the decay of the Z boson into bottom quarks}",
    eprint = "hep-ph/9712228",
    archivePrefix = "arXiv",
    reportNumber = "MPI-PHT-97-81, TTP-97-52",
    doi = "10.1016/S0370-2693(98)00220-2",
    journal = "Phys. Lett. B",
    volume = "426",
    pages = "125--132",
    year = "1998"
}

@article{Fleischer:1992fq,
    author = "Fleischer, J. and Tarasov, O. V. and Jegerlehner, F. and Raczka, P.",
    title = "{Two loop O (alpha-s G (mu) m (t)**2) corrections to the partial decay width of the Z0 into b anti-b final states in the large top mass limit}",
    reportNumber = "BI-TP-92-31, PSI-PR-92-21",
    doi = "10.1016/0370-2693(92)90909-N",
    journal = "Phys. Lett. B",
    volume = "293",
    pages = "437--444",
    year = "1992"
}

@article{Rijken:1995gi,
    author = "Rijken, P. J. and van Neerven, W. L.",
    title = "{Heavy flavor contributions to the Drell-Yan cross-section}",
    eprint = "hep-ph/9501373",
    archivePrefix = "arXiv",
    reportNumber = "INLO-PUB-1-95",
    doi = "10.1103/PhysRevD.52.149",
    journal = "Phys. Rev. D",
    volume = "52",
    pages = "149--161",
    year = "1995"
}

@article{Buchalla:1992zm,
    author = "Buchalla, Gerhard and Buras, Andrzej J.",
    title = "{QCD corrections to the $\bar s d Z$ vertex for arbitrary top quark mass}",
    reportNumber = "MPI-PTH-111-92, TUM-T31-36-92",
    doi = "10.1016/0550-3213(93)90110-B",
    journal = "Nucl. Phys. B",
    volume = "398",
    pages = "285--300",
    year = "1993"
}

@article{Degrassi:1993ij,
    author = "Degrassi, Giuseppe",
    title = "{Current algebra approach to heavy top effects in Z ---{\ensuremath{>}} b + anti-b}",
    eprint = "hep-ph/9302288",
    archivePrefix = "arXiv",
    reportNumber = "DFPD-93-TH-03",
    doi = "10.1016/0550-3213(93)90058-W",
    journal = "Nucl. Phys. B",
    volume = "407",
    pages = "271--289",
    year = "1993"
}

@article{Djouadi:1987gn,
    author = "Djouadi, A. and Verzegnassi, C.",
    title = "{Virtual Very Heavy Top Effects in LEP / SLC Precision Measurements}",
    reportNumber = "PM-87/13",
    doi = "10.1016/0370-2693(87)91206-8",
    journal = "Phys. Lett. B",
    volume = "195",
    pages = "265--271",
    year = "1987"
}

@article{Djouadi:1987di,
    author = "Djouadi, A.",
    title = "{O(alpha alpha-s) Vacuum Polarization Functions of the Standard Model Gauge Bosons}",
    reportNumber = "PM/87-53",
    doi = "10.1007/BF02812964",
    journal = "Nuovo Cim. A",
    volume = "100",
    pages = "357",
    year = "1988"
}

@article{Djouadi:1993ss,
    author = "Djouadi, A. and Gambino, P.",
    title = "{Electroweak gauge bosons selfenergies: Complete QCD corrections}",
    eprint = "hep-ph/9309298",
    archivePrefix = "arXiv",
    reportNumber = "UDEM-LPN-TH-93-169, NYU-TH-93-09-04",
    doi = "10.1103/PhysRevD.49.3499",
    journal = "Phys. Rev. D",
    volume = "49",
    pages = "3499--3511",
    year = "1994",
    note = "[Erratum: Phys.Rev.D 53, 4111 (1996)]"
}

@article{Kniehl:1989yc,
    author = "Kniehl, Bernd A.",
    title = "{Two Loop Corrections to the Vacuum Polarizations in Perturbative QCD}",
    reportNumber = "MAD/PH/539",
    doi = "10.1016/0550-3213(90)90552-O",
    journal = "Nucl. Phys. B",
    volume = "347",
    pages = "86--104",
    year = "1990"
}

@article{Kniehl:1991gu,
    author = "Kniehl, Bernd A. and Sirlin, Alberto",
    title = "{Dispersion relations for vacuum polarization functions in electroweak physics}",
    reportNumber = "DESY-91-103, MAD-PH-670",
    doi = "10.1016/0550-3213(92)90232-Z",
    journal = "Nucl. Phys. B",
    volume = "371",
    pages = "141--148",
    year = "1992"
}

@article{Chetyrkin:1993jp,
    author = "Chetyrkin, K. G. and Kwiatkowski, A. and Steinhauser, M.",
    title = "{Leading top mass corrections of order O (alpha alpha-s m-t**2 / M-W**2) to partial decay rate gamma (Z ---{\ensuremath{>}} b anti-b)}",
    reportNumber = "TTP-93-12",
    doi = "10.1142/S0217732393003172",
    journal = "Mod. Phys. Lett. A",
    volume = "8",
    pages = "2785--2792",
    year = "1993"
}

@article{Armadillo:2025mfx,
    author = "Armadillo, Tommaso and Devoto, Simone and Dradi, Michele and Vicini, Alessandro",
    title = "{Towards the two-loop electroweak corrections to the Drell-Yan process: the infrared structure}",
    eprint = "2511.20365",
    archivePrefix = "arXiv",
    primaryClass = "hep-ph",
    reportNumber = "TIF-UNIMI-2025-22",
    doi = "10.1007/JHEP08(2026)135",
    journal = "JHEP",
    volume = "08",
    pages = "135",
    year = "2026"
}

@article{Armadillo:2026wdb,
    author = "Armadillo, Tommaso and Devoto, Simone and Dradi, Michele and Vicini, Alessandro",
    title = "{Towards the two-loop electroweak corrections to the Drell-Yan process: the complete fermionic contributions}",
    eprint = "2605.28667",
    archivePrefix = "arXiv",
    primaryClass = "hep-ph",
    doi = "10.1007/JHEP10(2026)058",
    journal = "JHEP",
    volume = "10",
    pages = "058",
    year = "2026"
}

@article{Freitas:2025vax,
    author = "Freitas, Ayres and Wallace, E. Jackson",
    title = "{Fermionic electroweak two-loop corrections to Drell-Yan and related processes}",
    eprint = "2512.15700",
    archivePrefix = "arXiv",
    primaryClass = "hep-ph",
    doi = "10.1007/JHEP05(2026)013",
    journal = "JHEP",
    volume = "05",
    pages = "013",
    year = "2026"
}

@article{Ahmadova:2026ggg,
    author = "Ahmadova, Fazila and Buonocore, Luca and Grazzini, Massimiliano and Savoini, Chiara",
    title = "{Non-factorisable electroweak virtual corrections to single-resonant processes}",
    eprint = "2605.09444",
    archivePrefix = "arXiv",
    primaryClass = "hep-ph",
    reportNumber = "ZU-TH 16/26, TUM-HEP-1603/26, CERN-TH-2026-103",
    doi = "10.1007/JHEP08(2026)196",
    journal = "JHEP",
    volume = "08",
    pages = "196",
    year = "2026"
}

@article{Chen:2020xot,
    author = "Chen, Lisong and Freitas, Ayres",
    title = "{Mixed EW-QCD leading fermionic three-loop corrections at $\mathcal{O}(\alpha_s\alpha^2)$ to electroweak precision observables}",
    eprint = "2012.08605",
    archivePrefix = "arXiv",
    primaryClass = "hep-ph",
    doi = "10.1007/JHEP03(2021)215",
    journal = "JHEP",
    volume = "03",
    pages = "215",
    year = "2021"
}

@article{Awramik:2006uz,
    author = "Awramik, M. and Czakon, M. and Freitas, A.",
    title = "{Electroweak two-loop corrections to the effective weak mixing angle}",
    eprint = "hep-ph/0608099",
    archivePrefix = "arXiv",
    reportNumber = "DESY-06-108, ZH-TH-17-06",
    doi = "10.1088/1126-6708/2006/11/048",
    journal = "JHEP",
    volume = "11",
    pages = "048",
    year = "2006"
}

@article{Duhr:2021vwj,
    author = "Duhr, Claude and Mistlberger, Bernhard",
    title = "{Lepton-pair production at hadron colliders at N$^{3}$LO in QCD}",
    eprint = "2111.10379",
    archivePrefix = "arXiv",
    primaryClass = "hep-ph",
    reportNumber = "BONN-TH-2021-12, SLAC-PUB-17632",
    doi = "10.1007/JHEP03(2022)116",
    journal = "JHEP",
    volume = "03",
    pages = "116",
    year = "2022"
}

@article{Larin:1994va,
    author = "Larin, S. A. and van Ritbergen, T. and Vermaseren, J. A. M.",
    title = "{The Large quark mass expansion of Gamma (Z0 ---{\ensuremath{>}} hadrons) and Gamma (tau- ---{\ensuremath{>}} tau-neutrino + hadrons) in the order alpha-s**3}",
    eprint = "hep-ph/9411260",
    archivePrefix = "arXiv",
    reportNumber = "NIKHEF-H-94-30",
    doi = "10.1016/0550-3213(94)00574-X",
    journal = "Nucl. Phys. B",
    volume = "438",
    pages = "278--306",
    year = "1995"
}

@article{deBlas:2021wap,
    author = "de Blas, J. and Ciuchini, M. and Franco, E. and Goncalves, A. and Mishima, S. and Pierini, M. and Reina, L. and Silvestrini, L.",
    title = "{Global analysis of electroweak data in the Standard Model}",
    eprint = "2112.07274",
    archivePrefix = "arXiv",
    primaryClass = "hep-ph",
    reportNumber = "KEK-TH-2378",
    doi = "10.1103/PhysRevD.106.033003",
    journal = "Phys. Rev. D",
    volume = "106",
    number = "3",
    pages = "033003",
    year = "2022"
}

@article{FCC:2018byv,
    author = "Abada, A. and others",
    collaboration = "FCC",
    title = "{FCC Physics Opportunities}: {Future Circular Collider Conceptual Design Report Volume 1}",
    reportNumber = "CERN-ACC-2018-0056",
    doi = "10.1140/epjc/s10052-019-6904-3",
    journal = "Eur. Phys. J. C",
    volume = "79",
    number = "6",
    pages = "474",
    year = "2019"
}

@article{CEPCStudyGroup:2018ghi,
    author = "Dong, Mingyi and others",
    editor = "Guimar{\~a}es da Costa, Jo{\~a}o Barreiro and others",
    collaboration = "CEPC Study Group",
    title = "{CEPC Conceptual Design Report: Volume 2 - Physics {\&} Detector}",
    eprint = "1811.10545",
    archivePrefix = "arXiv",
    primaryClass = "hep-ex",
    reportNumber = "IHEP-CEPC-DR-2018-02, IHEP-EP-2018-01, IHEP-TH-2018-01",
    month = "11",
    year = "2018"
}

\end{document}